\documentclass[11pt]{article}
\usepackage[utf8]{inputenc}
\usepackage[T1]{fontenc}
\usepackage[sc]{mathpazo}
\usepackage{microtype}
\usepackage{amsmath,xcolor}
\usepackage{amssymb}
\usepackage{bm,float}
\usepackage{dsfont}
\usepackage{authblk}
\usepackage{fullpage,caption,wrapfig}
\usepackage{comment}
\usepackage{mathtools}
\usepackage[shortlabels]{enumitem}
\usepackage[backend=bibtex, style=trad-alpha, backref=true,maxbibnames=99, url=true]{biblatex} 
\usepackage{bbm}
\usepackage{tikz}
\usepackage{subcaption}

\usepackage{nicefrac}

\usepackage{nag,tikz}
\usetikzlibrary{calc}
\usetikzlibrary{decorations.pathreplacing}
\usetikzlibrary{shapes, patterns, decorations, fit, intersections, arrows, automata, positioning}

\usepackage{algorithm,algpseudocode}
\usepackage{multicol}
\usepackage[scaled]{helvet} 
\usepackage{amsthm}
\usepackage{hyperref}
\hypersetup{
    colorlinks=true,
    linkcolor=violet,
    filecolor=magenta,      
    urlcolor=cyan,
    citecolor=blue,
    pdffitwindow=true,
}\usepackage[capitalize, nameinlink]{cleveref}
\algrenewcommand\algorithmicrequire{\textbf{Input:}}
\algrenewcommand\algorithmicensure{\textbf{Output:}}

\theoremstyle{plain}
\newtheorem{theorem}{Theorem}[section]
\newtheorem{lemma}[theorem]{Lemma}
\newtheorem{conjecture}[theorem]{Conjecture}
\Crefname{conjecture}{Conjecture}{Conjectures}
\newtheorem{claim}[theorem]{Claim}
\Crefname{claim}{Claim}{Claims}
\theoremstyle{definition}
\newtheorem{definition}[theorem]{Definition}

\newcommand{\old}[1]{}

\newcommand{\poly}{\text{poly}}

\newcommand{\R}{\ensuremath{\mathbb R}}

\newcommand{\nnote}[1]{{\color{yellow!50!black}\em \small [Neil: #1]}}

\newcommand{\zsnote}[1]{{\color{yellow!50!black}\em \small [ZS: #1]}}

\def\b1{{\bf 1}}
\def\1{{\bf 1}}

\def\eps{{\epsilon}}

\def\cN{{\cal N}}

\def\cL{{\cal L}}

\def\R{\mathbb{R}}

\newcommand{\declareperson}[1]{\expandafter\newcommand\csname#1\endcsname[1]{\textcolor{orange}{#1: ##1}}}

\declareperson{Nathan}
\DeclareFieldFormat{titlecase}{#1} 
\AtEveryBibitem{%
  \clearfield{issn}%
  \iffieldundef{doi}{}{\clearfield{url}}
  \ifentrytype{inproceedings}{\clearname{editor}\clearlist{publisher}\clearlist{location}\clearfield{series}\clearfield{volume}}{}%
}

\hypersetup{ colorlinks=true, linkcolor=blue, filecolor=magenta, urlcolor=blue, }

\title{Removing Spanning Trees Better Than Nash-Williams\thanks{The first and third authors were supported by the NSF CAREER grant CCF-2442250.}}
\author[1]{Nathan Klein}
\affil[1]{Boston University}
\author[2]{Neil Olver}
\affil[2]{London School of Economics
 and Political Science}
\author[1]{Zi Song Yeoh}

\begin{document}
\maketitle

\begin{abstract}
A conjecture of Pritchard states that every $k$-edge-connected graph $G$ contains a spanning tree whose deletion only decreases the edge connectivity of $G$ by $o(k)$. 
We give a constructive proof of this conjecture: we show that a spanning tree can be found whose deletion reduces the edge-connectivity by $O(k/\sqrt{\log k})$. The best result previously obtained in the published literature is a decrease of $\lceil k/2\rceil+1$, a simple consequence of the Nash-Williams tree-packing theorem.

Recently, OpenAI released a manuscript describing a proof of the strong thin tree conjecture: that every $k$-edge-connected graph contains a spanning tree with at most an $O(1/k)$ fraction of the edges across every cut of the graph. 
This also implies Pritchard's conjecture, and in fact shows that a spanning tree can be found whose deletion decreases the edge connectivity only by $O(1)$. 
Our techniques are completely different and much more elementary.  
Further, they give new insight into the structure of small cuts in graphs. 

We also discuss some other consequences for the closely related \emph{splitting hypothesis} of Bang-Jensen and Yeo: that every $k$-edge-connected graph can be split into two spanning subgraphs that are $k/2-O(1)$ connected. 
\end{abstract}


\section{Introduction}

In 2004, Bang-Jensen and Yeo~\cite{BY04} studied the following problem. Given a positive integer $k$, let $f(k)$ be the minimum value so that the edges of every $f(k)$-edge-connected graph can be split into two disjoint $k$-edge-connected spanning subgraphs. The Nash-Williams theorem \cite{NW61}, which states that every $k$-edge-connected graph contains $\lfloor \frac{k}{2} \rfloor$ disjoint spanning trees, demonstrates that $f(k) \le 4k$. Bang-Jensen and Yeo conjectured that $f(k) \le 2k+O(1)$. This conjecture is known as the \emph{splitting hypothesis}. 

One can generalize the splitting hypothesis: let $f(k_1,k_2)$ be the smallest integer so that every $f(k_1,k_2)$-edge-connected graph can be split into a $k_1$-edge-connected and a $k_2$-edge-connected spanning subgraph. Nash-Williams again implies $f(k_1,k_2) \le 2(k_1+k_2)$. In 2007, DeVos~\cite{DeVos07} conjectured that $f(k_1,k_2) \le k_1+k_2+2$, a strengthening of the original splitting hypothesis, partially based on the fact that $f(1,1)=4$. Noticing that very little progress had been made on this question, Pritchard~\cite{Pritchard} asked whether we can determine $f(k,1)$, and made the following conjecture.

\begin{conjecture}[Pritchard's Conjecture]
$f(k,1) \le k+o(k)$.
\end{conjecture}
Equivalently, given a $k$-edge-connected graph $G$, the conjecture is that there exists a spanning tree $T$ such that removing $T$ from $G$ yields a $(k-o(k))$-edge-connected graph. This conjecture is well-motivated by practical applications: for example, a company owning a network may wish to sell a spanning tree to another party. Selling an arbitrary spanning tree could destroy the connectivity of the original network. If the conjecture holds, a spanning tree can always be found whose removal does not significantly reduce the impact of the original one. Here we prove this conjecture, improving on the simple bound $f(k,1) \le 2k+2$. 

The strong thin tree conjecture, a strengthening of a conjecture of Goddyn \cite{God04} proposed by Asadpour, Goemans, M\k{a}dry, Oveis Gharan and Saberi~\cite{AGMOS17}, states that every $k$-edge-connected graph contains an $O(1/k)$-thin tree, that is, a spanning tree containing at most an $O(\frac{1}{k})$ fraction of the edges in every cut of the graph. This conjecture implies the stronger $f(k,1)\le k+O(1)$. Asadpour et al.~\cite{AGMOS17} showed that a constructive proof of this would imply an $O(1)$ approximation algorithm for the asymmetric traveling salespeson problem (ATSP), a question later resolved by Svensson, Tarnawski, and V{\'e}gh~\cite{STV18} using different methods.

\cite{AGMOS17} also showed that every $k$-edge-connected graph has an $O(\frac{\log n}{k \log \log n})$-thin tree, which was then improved to $O(\frac{\poly \log\log n}{k})$ by Anari and Oveis Gharan \cite{AO15}. Progress was also made in the setting where the tree does not need to be thin on all cuts. Olver and Zenklusen~\cite{OZ13} showed that the strong thin tree conjecture is true if one only cares about thinness on an arbitrary chain of cuts. Following this, Klein and Olver~\cite{KO23} obtained the same result but for an arbitrary laminar family, and Klein, Olver and Yeoh~\cite{KOY26} demonstrated it for the set of $\eta$-near minimum cuts of the graph for $\eta \le \frac{1}{40}$. 

OpenAI recently released a manuscript proving the strong thin tree conjecture \cite{OpenAIStrongThinTree} as well as a polynomial time algorithm to construct a thin tree \cite{OpenAIStrongThinTreeAlgorithmic}. Their proof builds on the work of Anari and Oveis Gharan \cite{AO15} and applies the Kadison-Singer theorem \cite{MSS13}. As mentioned, this implies $f(k,1) \le k+O(1)$, an even stronger version of Pritchard's conjecture.
Our guarantee is weaker, proving only that $f(k,1) \le k+O(k/\sqrt{\log k})$. 
However, our result is much simpler, and purely combinatorial. 
We hope our techniques may help in resolving the conjecture of DeVos~\cite{DeVos07}; currently, the only known value is $f(1,1)$. 

Our proof is based on iteratively finding a spanning tree which is thin with respect to a fixed laminar family using \cite{KO23}. 
To prove the conjecture, given a $k$-edge-connected graph $G$, we first reserve $C=o(k)$ trees among its at least $\lfloor \frac{k}{2}\rfloor$ edge disjoint spanning trees. We then show that the set of cuts smaller than $\frac{3}{4}k-O(C)$ (in the remaining, non-reserved edges of $G$) form a laminar family $\cL$. We then find a tree $T$ which has at most an $O(1/C)$ fraction of the edges across each cut in $\cL$, which demonstrates that after removing $T$ from $G$, the graph remains $\frac{3}{4}k-O(C)$ edge-connected. 
To obtain connectivity $k-o(k)$, we repeat (a strengthened version of) this procedure $O(\log\log k)$ times. In particular, each iteration \textit{adds back} edges from the reserved set to increase the connectivity of the base graph from $(1-\epsilon)k-o(k)$ to $(1-\frac{3}{4}\epsilon)k-o(k)$; this is then repeated until connectivity $k-O(k/\sqrt{\log k})$ is obtained. We are able to show that at each step, the set of cuts with fewer than $(1-\frac{3}{4}\epsilon)k$ edges can be partitioned into $O(\epsilon^{-2})$ laminar families. This allows us to again apply \cite{KO23}, extended to work with more than one laminar family through a simple iterative process. 

The fact that the set of cuts of value less than $(1-\frac{3}{4}\epsilon)k$ in a graph with $\frac{k}{2}$ spanning trees and connectivity at least $(1-\epsilon)k$ can be partitioned into $O(\epsilon^{-2})$ laminar families is, we believe, surprising and possibly of independent interest. 
For example, this is not true for the set of $\epsilon$-near-minimum cuts of a graph, of which there can be as many as ${n \choose 2}$ (even for $\epsilon=0$). An open question arising from this work is whether the connectivity condition can be dropped, which would make iteratively improving the connectivity of the base graph unnecessary: the desired tree could be found in one shot. 
\begin{conjecture}\label{conj:coloring-conjecture}
    Let $G$ be a graph containing $t$ edge-disjoint spanning trees. Then, for any $\epsilon>0$, the set of cuts containing at most $(2-\epsilon)t$ edges can be partitioned into $f(\epsilon)$ laminar families, for some function $f$ depending only on $\epsilon$. 
\end{conjecture}

We then turn to the splitting hypothesis. We note that a lemma in the OpenAI manuscript \cite{OpenAIStrongThinTree} can be used to imply that $f(k,k) \le 3k+o(k)$, i.e., that every $k$-edge-connected graph can be split into two $\frac{k}{3}-o(k)$ edge-connected graphs. We show that our techniques imply a weaker claim: for every $\epsilon>0$, there exists a $\delta>0$ so that every $k$-edge-connected graph can be split into a $(1-\epsilon)k$-edge-connected graph and a $\delta k$-edge-connected graph. Resolving the splitting hypothesis remains a fascinating open problem. Based on the recent progress, we also conjecture that the following statement is true:
\begin{conjecture}[Proportional Splitting Hypothesis]
    For any $\epsilon \in (0,\frac{1}{2})$, there exists an integer $k$ so that every $k$-edge-connected graph $G=(V,E)$ has a subset $F \subseteq E$ such that for every $\emptyset \subsetneq S \subsetneq V$,
    $$\frac{1}{2}-\epsilon \le \frac{|F\cap \delta(S)|}{|\delta(S)|} \le \frac{1}{2}+\epsilon.$$
\end{conjecture}
We remark that Kadison-Singer \cite{MSS13} implies the above for graphs with sufficiently small effective resistance, such as edge transitive graphs (see \cite{HO14}). 
The following is open as well, and is due to DeVos:
\begin{conjecture}[Weak Proportional Splitting Hypothesis \cite{DeVos07}]
    There exists a constant $\delta>0$ and a $k$ so that for every $k$-edge-connected graph $G=(V,E)$, there exists a subset $F \subseteq E$ such that for every $\emptyset \subsetneq S \subsetneq V$,
    $$\delta \le \frac{|F \cap \delta(S)|}{|\delta(S)|} \le 1-\delta.$$
    DeVos in particular conjectured one can set $\delta=1/3$. 
\end{conjecture}





\section{Preliminaries}

\textbf{Cuts and Connectivity.} All graphs in this paper are finite undirected multigraphs on at least two vertices. The edge connectivity of a graph $G$ is denoted by $\lambda(G)$. For a graph $G$ and subgraph $H$, we write $G-H$ to denote the subgraph obtained by deleting the edges of $H$ from $G$. Given $S \subseteq V$, we write $\delta_G(S)$ to denote the set of edges of $G$ with exactly one endpoint in $S$.
We will often conflate a cut in a graph $G$ with one of its shores.

\medskip

\noindent \textbf{Fundamental Cuts.} A cut $S\subseteq V$ is a fundamental cut of a spanning tree $T$ if $|\delta(S) \cap T| = 1$. Note that the set of fundamental cuts which do not contain a fixed root vertex form a laminar family. 

\medskip 

\noindent \textbf{Nash-Williams.} Nash-Williams~\cite{NW61} proved that every $k$-edge-connected graph contains $\lfloor \frac{k}{2} \rfloor$ edge disjoint spanning trees. A packing of $\lfloor \frac{k}{2} \rfloor$ trees can be found in polynomial time using a variety of methods, see, e.g., Schrijver~\cite{Sch03}. 

\medskip

\noindent \textbf{The Spanning Tree Polytope.} Given a graph $G$, let $P_{ST}(G)$ be the convex hull of the set of characteristic vectors of all spanning trees of $G$.

\medskip

\noindent \textbf{Circle Graphs.} A graph $G=(V,E)$ is a \emph{circle graph} if a collection of $|V|$ chords, one representing each vertex, can be drawn on a circle so that $\{u,v\} \in E$ if and only if the chords representing $u$ and $v$ cross one another. 

\medskip

\noindent \textbf{Crossing and the Cross Graph.} Two cuts $A,B \subseteq V$ \textit{cross} if $A\setminus B, B\setminus A, A \cap B$ and $V \setminus (A \cup B)$ are all non-empty. Given a collection of cuts $\cN$, the cross graph of $\cN$ has a vertex for each $S \in \cN$ and an edge between two vertices if their corresponding cuts cross. 

\medskip

\noindent \textbf{Near Minimum Cuts.} $S \subseteq V$ is called an $\eta$-near minimum cut of $G$ if $|\delta(S)| < (1+\eta)\lambda(G)$. 

\medskip
 
\noindent \textbf{The Polygon Representation.} Bencz{\'u}r and Goemans \cite{Ben95,BG08} proved that for $\eta \le \frac{1}{5}$, the set of $\eta$-near minimum cuts of a graph can be represented by a hierarchy of convex polygons, an extension of the cactus representation for the set of minimum cuts \cite{DKL76}. We refer the reader to \cite{BG08} for further details. In this work, we will only use a single consequence of this representation: that the intersection graph of the set of near minimum cuts for $\eta \le \frac{1}{5}$ is a circle graph. We note that what is formally shown in \cite{Ben95,BG08} is that each \textit{connected component} of crossing cuts in the cross graph can be (among other things) represented by a circle graph, however it is easy to see that the disjoint union of circle graphs is a circle graph.


\section{Main Theorem}
We prove Pritchard's conjecture.
\begin{theorem}\label{thm:weak-pritchard}
For every multigraph $G$ with $\lambda(G) \ge k$, there is a spanning tree $T \subseteq G$ such that
$$\lambda(G - T) \ge k - O(k/\sqrt{\log k}).$$
Moreover, such a $T$ can be found in polynomial time.
\end{theorem}
Our main tool is the following result on the thin tree conjecture for laminar families of cuts from \cite{KO23}:
\begin{theorem}\label{thm:thin-tree-for-laminar}\cite{KO23}
Let $G$ be a connected multigraph and $x \in P_{ST}(G)$. Let $\mathcal{L}$ be a laminar family on $V(G)$. Then, there is a spanning tree $T \subseteq G$ such that 
$$|\delta_{T}(S)| \le 22x(\delta_{G}(S)) \;\forall S \in \mathcal{L}.$$
Moreover, $T$ can be found in polynomial time.
\end{theorem}

\subsection{A Warm-up: Improving on Nash-Williams}\label{subsec:34-case}

Before this work, it was open to show the existence of a tree $T$ so that $\lambda(G-T)$ was greater than $\lfloor \frac{k}{2} \rfloor -1$ for any value of $k$. As a warm-up, we show an elementary argument beating this bound using the laminar thin tree bound of Klein and Olver \cite{KO23}. We in fact prove a slightly more general statement about finding the union of some number of $C$ trees whose removal does not reduce the edge connectivity of the graph by too much: we will use this statement in the following sections. 
\begin{lemma}\label{lem:pritchard-3-4}
Let $G$ be a connected multigraph and $k = \lambda(G)$. 
Then we can efficiently find a spanning tree $T$ of $G$ such that
$$\lambda(G-T) \ge \frac{3}{4}k - 67.$$
More generally, for all positive integers $C \le \lfloor k/2 \rfloor$, we can efficiently find a subgraph $G' \subseteq G$ that is the union of $C$ edge-disjoint spanning trees such that $G-G'$ contains $\lfloor k/2\rfloor-44C$ edge-disjoint spanning trees and 
$$\lambda(G-G') \ge \frac{3}{4}k - 67C.$$
\end{lemma}
\begin{proof}
For the rest of the section, we assume that $k$ is even and prove the lemma with $67$ replaced by $66$. We will prove the more general statement of the lemma, as we can recover the initial statement by setting $C=1$. 

By the Nash-Williams tree packing theorem, $G$ contains $k/2$ edge-disjoint spanning trees. Moreover, we can find such a packing in polynomial time.   
Let $H$ be the union of $44C$ of these spanning trees, and $R = G-H$ be the remaining graph, which contains $k/2-44C$ of these spanning trees. 
Clearly $\lambda(R) \ge k/2-44C$.

Pick an arbitrary root vertex $r \in V(G)$, and let 
\begin{equation}\label{eq:narrow}
\mathcal{N}=\{S \subseteq V(G) \setminus \{r\}: |\delta_R(S)| < 3k/4-66C\}.
\end{equation}
be the set of cuts that are below the desired connectivity. We will fix these cuts by adding back edges from the removed set. 
Note that for any $G' \subseteq H$ and any cut $S \subseteq V(G) \setminus \{r\}$ such that $S \not\in \mathcal{N}$, we have 
$$|\delta_{G-G'}(S)| \ge |\delta_{R}(S)| \ge 3k/4-66C.$$
So it suffices to choose $G'$ to ensure $|\delta_{G-G'}(S)| \ge 3k/4-66C$ for all $S \in \mathcal{N}$.

The key observation is that $\mathcal{N}$ is laminar. This will follow quickly from the following basic fact.
\begin{claim}\label{clm:fundcuts_noncrossing}
Suppose $T$ is a spanning tree crossing two cuts $S_1$ and $S_2$ exactly once. Then $S_1$ and $S_2$ do not cross.
\end{claim}
\begin{proof}
 The set of all single-edge cuts of a spanning tree $T$ are precisely the fundamental cuts of $T$, which form a laminar family.
\end{proof}
\begin{lemma}\label{lem:clique-number-small-special-case}
$\mathcal{N}$ is a laminar family.
\end{lemma}
\begin{proof}
Note that $R$ contains at least $k/2 -44C$ edge-disjoint spanning trees; let $T_1,T_2,\dots,T_{k/2-44C}$ be any choice of such. 
Suppose $S_1,S_2 \in \mathcal{N}$ cross. 
Then for every spanning tree $T_i$, \Cref{clm:fundcuts_noncrossing} yields
$$|\delta_{T_i}(S_1)| + |\delta_{T_i}(S_2)| \ge 3.$$
Summing over all $T_i$ gives
$$|\delta_{R}(S_1)|+|\delta_R(S_2)| \ge \sum_{i=1}^{k/2-44C}(|\delta_{T_i}(S_1)| + |\delta_{T_i}(S_2)|) \ge 3\left(\tfrac{k}{2} - 44C\right).$$
However, we also know that
$$|\delta_{R}(S_1)|+|\delta_R(S_2)| < 2\left(\tfrac{3k}{4}-66C\right) = 3\left(\tfrac{k}{2}-44C\right),$$
which is a contradiction.
\end{proof}
Note that $\cN$ can be computed in polynomial time, as every cut in $\cN$ is crossed exactly once by one of the trees. 

Partition $H$ into subgraphs $H_1,H_2,\dots,H_C$ such that $H_i$ is the union of $44$ edge-disjoint spanning trees for all $i$. For each $H_i$, use \Cref{thm:thin-tree-for-laminar} to choose a suitable $T_i \subseteq H_i$. Let $x \in \R^{E(G)}$ be defined by $x_e = 1/44$ for $e \in E(H_i)$, and $x_e = 0$ for $e \notin E(H_i)$. Since $H_i$ is the union of $44$ spanning trees, $x \in P_{ST}(G)$, since it is the average of the incidence vectors of $44$ spanning trees. By \Cref{thm:thin-tree-for-laminar}, we can efficiently find a spanning tree $T_i \subseteq H_i$ such that
$$|\delta_{T_i}(S)| \le 22x(\delta_{H_i}(S)) = \frac{1}{2}|\delta_{H_i}(S)|\;\forall S \in \mathcal{N}.$$
Let $G' = \bigcup_{i=1}^{C}T_i$. Summing the equation above over all $i \in [C]$ gives $|\delta_{G'}(S)| \le \frac{1}{2}|\delta_{H}(S)|$. Hence, for all $S \in \mathcal{N}$, we have
\begin{align*}
|\delta_{G-G'}(S)| &= |\delta_G(S)| - |\delta_{G'}(S)|
\\&\ge \frac{1}{2}|\delta_G(S)| + \frac{1}{2}(|\delta_G(S)| - |\delta_{H}(S)|) 
\\&= \frac{1}{2}|\delta_G(S)| + \frac{1}{2}|\delta_{R}(S)|
\\&\ge \frac{1}{2}k + \frac{1}{2}(k/2-44C)
\\&\ge \frac{3}{4}k-66C.\qedhere 
\end{align*}
\end{proof}

\subsection{Going from $3k/4 - O(1)$ to $k-O(k/\sqrt{\log k})$}

We now extend the ideas in \Cref{subsec:34-case} into a full proof of \Cref{thm:weak-pritchard}. 
We assume for convenience that $k$ is even for the remainder of the proof; otherwise, apply the argument to any $(k-1)$-edge-connected subgraph of $G$.

We will describe an iterative procedure. The following definition captures the guarantee we will obtain via this procedure.


\begin{definition}
    We say that a spanning subgraph $H$ of $G$ is an \emph{$(\eta, r, C)$-subgraph} if 
    \begin{enumerate}[(i)]
            \item $H$ is the union of $r$ edge-disjoint spanning trees;
        \item $\lambda(G-H) \geq (1-\eta)k -88C$; and 
            \item $G-H$ contains the union of $k/2 - 44C$ edge-disjoint spanning trees.
        \end{enumerate}
\end{definition}
Our goal is to construct an $(\eta, 1, C)$-subgraph with $\eta = O(1/\sqrt{\log k})$ and $C = O(k/\sqrt{\log k})$.
We will choose $C$ later; it will not exceed $\sqrt{k}$.
We assume that $k$ is large enough that $88C \leq k/4$. 

We first apply \Cref{lem:pritchard-3-4}, but with our large value of $C$, to produce a $(1/4, C, C)$-subgraph, which we denote by $H_0$.
We will now produce a sequence $H_0, H_1, \ldots, H_s$, with $H_i$ a subgraph of $H_{i-1}$, and $H_i$ being an $(\eta_i, r_i, C)$-subgraph, for a sequence $\eta_0, \ldots, \eta_s$ that will geometrically decrease. 
This sequence will be provided immediately from the following key lemma.
\begin{lemma}\label{lem:pritchard-inductive-step}
Suppose $H$ is an $(\eta, r, C)$-subgraph, with $\eta \leq \nicefrac{1}{4}$, $88C \leq k/4$ and $r$ a multiple of $\alpha := 44^{\lfloor 4\eta^{-2}\rfloor}$. 
Then we can efficiently construct a $(\tfrac34\eta, r/\alpha, C)$-subgraph $H'$.
\end{lemma}
Before proving the lemma, let us see how it finishes the proof of \Cref{thm:weak-pritchard}.
\begin{proof}[Proof of \cref{thm:weak-pritchard}]
Define $\eta_i:=\frac14\left(\frac34\right)^i$ for all $i \geq 0$.
Choose $s$ such that $\sqrt{20/\log_{44} k} \leq \eta_s \leq 2\sqrt{20/\log_{44} k}$, 
and then define
\[ 
    r_i := \prod_{j=i}^{s-1}44^{\lfloor 4\eta_j^{-2}\rfloor} \quad \text{for all }i \geq 0, \qquad C := r_0. 
\]
Given a $(\eta_i, r_i, C)$-subgraph $H_i$, the lemma immediately provides us with a $(\eta_{i+1}, r_{i+1}, C)$-subgraph $H_{i+1}$, so we can inductively construct an $(\eta_s, r_s, C)$-subgraph $H_s$ starting from $H_0$ by repeatedly invoking \Cref{lem:pritchard-inductive-step}.
Then $\eta_s = O(1/\sqrt{\log k})$, $r_s = 1$ and
\[ C \leq 44^{4\sum_{j=1}^{s}\eta_j^{-2}} \le 44^{10\eta_s^{-2}} \leq 44^{\log_{44}k/2} \leq \sqrt{k}.
\]
Thus $H_s$ is our desired spanning tree.
\end{proof}

It remains to prove \Cref{lem:pritchard-inductive-step}. We use a similar idea as in the warm-up, but there is one step that requires additional work. Similarly to before, pick a root node $r \in V(G)$ and let 
\begin{equation}
    \label{eq:narrow-main}
    \mathcal{N} = \left\{S \subseteq V(G) \setminus \{r\}: |\delta_{G-H}(S)| < k\left(1-\tfrac{3}{4}\eta\right)-88C\right\}.
\end{equation}
The problem is that $\mathcal{N}$ is not necessarily a laminar family for $\eta < 1$, due to the more permissive bound. 
However, it turns out that it is actually the union of $\lfloor 4\eta^{-2} \rfloor$ laminar families! This is the main structural observation that powers our proof, and we give two proofs in \Cref{subsec:nmc-structure}, one via the polygon representation of near-minimum cuts and one without needing any prerequisites.


Suppose we know that $\mathcal{N}$ is the union of $q := \lfloor 4\eta^{-2} \rfloor$ laminar families (and we can find such laminar families efficiently).
Let $\mathcal{N} = \cL_1 \cup \cL_2 \cup \dots \cup \cL_q$ where $\cL_i$ are laminar families of cuts of $G$. 
We will choose $H'$ to be a spanning subgraph of $H$ that is the union of $r/\alpha$ edge-disjoint spanning trees.
Property (iii) of a $(\tfrac34\eta,  r / \alpha, C)$-subgraph is then trivially satisfied, since it is satisfied by $H$.
As before, it is sufficient to in addition ensure that
\[ 
|\delta_{G-H'}(S)| \ge k\left(1-\frac{3}{4}\eta\right)-88C \quad \text{for all } S \in \mathcal{N};
\]
cuts $S \subseteq V(G) \setminus \{r\}$ with $S \notin \mathcal{N}$ satisfy $|\delta_{G-H'}(S)| \geq |\delta_{G-H}(S)| \geq k(1-\tfrac34\eta) - 88C$  immediately.

Let $H'_0 = H$. We construct $H'_1,H'_2,\dots,H'_q$ such that
\begin{itemize}
    \item $E(H'_i) \subseteq E(H'_{i-1})$ for all $1 \leq i \leq q$.
    \item $H'_i$ is the disjoint union of $r/44^i$ spanning trees.
    \item $|\delta_{G-H'_i}(S)| \ge k\left(1-\frac{3}{4}\eta\right)-88C$ for all $S \in \cL_i$.
\end{itemize}
Taking $H' = H'_q$ finishes the proof of \Cref{lem:pritchard-inductive-step} (recall $\alpha = 44^q$).

To construct $H'_i$ from $H'_{i-1}$, we split the $r/44^{i-1}$ spanning trees of $H'_{i-1}$ into $r/44^i$ groups of $44$. 
Call the subgraphs spanned by these groups $F_{1},F_{2},\dots,F_{r/44^i}$. 
Using \Cref{thm:thin-tree-for-laminar}, within each group $F_j$, we find a spanning tree $T_j$ such that for all $S \in \cL_i$, 
\[ 
    |\delta_{T_j}(S)| \le \frac{1}{2}|\delta_{F_j}(S)|.
\]
Hence, letting $H'_i = T_1 \cup T_2 \cup \dots T_{r/44^i}$ gives 
$$|\delta_{H'_i}(S)| \le \frac{1}{2}\sum_{j=1}^{r/44^i}|\delta_{F_j}(S)| \le \frac{1}{2}|\delta_{H'_{i-1}}(S)|.$$
Thus, we get
\begin{align*}
|\delta_{G-H'_i}(S)| &= |\delta_G(S)| - |\delta_{H'_i}(S)|
\\&\ge \frac{1}{2}|\delta_G(S)| + \frac{1}{2}\bigl(|\delta_G(S)| - |\delta_{H'_{i-1}}(S)|\bigr)
\\&= \frac{1}{2}|\delta_G(S)| + \frac{1}{2}|\delta_{G-H'_{i-1}}(S)|
\\&\ge \frac{1}{2}k + \frac{1}{2}\Bigl(k\bigl(1-\eta\bigr)-88 C\Bigr) 
\\&= k\left(1-\tfrac{1}{2}\eta\right)-44C
\\&\ge k\left(1-\tfrac{3}{4}\eta\right)-88C.
\end{align*}

\subsection{Structure of Near Min Cuts in Tree-Packed Graphs}\label{subsec:nmc-structure}
To finish the proof, we show that the set 
$$\mathcal{N} = \left\{S \subseteq V(G) \setminus \{r\}: |\delta_{G-H}(S)| < k\left(1-\tfrac{3}{4}\eta\right)-88C\right\}$$
is the union of few laminar families. Here is the precise statement.
\begin{lemma}\label{lem:union-of-few-laminar-families}
Let $G'$ be a graph containing $t$ edge-disjoint spanning trees and satisfying $\lambda(G') \ge (2-\eps)t$, for some $0 < \eps < 4/5$. Let 
\[
\mathcal{C} = \left\{S \subseteq V(G') \setminus \{r\}: |\delta_{G'}(S)| < t\left(2-\tfrac{3}{4}\eps\right)\right\}.
\]
Then $\mathcal{C}$ is a union of at most $13\eps^{-2}$ laminar families, and these can be found efficiently.
\end{lemma}
We can apply this lemma with $G'=G-H$, $t = k/2 - 44C$ and $\eps = 2\eta k / (k - 88C)$, since $G-H$ contains $k/2-44C$ spanning trees and 
$\lambda(G-H) \geq (1-\eta)k - 88C = (2-\epsilon)t$ (also $\eps < 4/5$ since $88C \leq k/4$ and $\eta \leq 1/4$).
The bound $t(2-\tfrac34\epsilon)$ equals $k(1-\tfrac34\eta) - 88C$, and so the lemma shows
that $\mathcal{N}$ can be covered by $13\eps^{-2} \leq \tfrac{13}{4}\eta^{-2} \leq 4\eta^{-2}$ laminar families.

We present two different proofs of \Cref{lem:union-of-few-laminar-families}, one via polygon representation and one that does not require any prerequisites. The second proof gives slightly worse constants: it shows that $\mathcal{C}$ is a union of $22\eps^{-2}$ laminar families.
\subsubsection{A Proof via the Polygon Representation of Near-Minimum Cuts}
The first proof uses the fact that $\mathcal{C}$ is a collection of $\nicefrac{1}{5}$-near minimum cuts of $G'$ and that the cross graph of the $\nicefrac{1}{5}$-near minimum cuts is a circle graph.
\begin{proof}[Proof of \Cref{lem:union-of-few-laminar-families}]
Let $G_{\mathcal{C}}$ denote the graph where the vertices are the elements of $\mathcal{C}$ and two vertices are adjacent iff the sets they represent cross. $G_{\mathcal{C}}$ is a circle graph since $\mathcal{C}$ is a collection of $1/5$-near minimum cuts of $G'$. 

Let $\chi(X)$ and $\omega(X)$ denote the chromatic number and the clique number of a graph $X$ respectively. 
Note that $\mathcal{C}$ is the disjoint union of $\chi(G_{\mathcal{C}})$ laminar families, since every independent set of $G_{\mathcal{C}}$ corresponds to a laminar family. \cite{Davies_2020} showed that if $X$ is a circle graph, then $\chi(X) \le 7\omega(X)^2$. Hence, we can focus on showing an upper bound for $\omega(X)$.

Suppose $S_1,S_2,\dots,S_l$ are pairwise-crossing sets in $\mathcal{C}$. Let $T_1,T_2,\dots,T_{t}$ be edge-disjoint spanning trees in $G'$. 
By \Cref{clm:fundcuts_noncrossing}, at most one of the sets $S_1,S_2,\dots,S_l$ can cross $T_i$ on exactly one edge. Hence, for each tree $T_i$,
$$\sum_{j=1}^{l}|\delta_{T_i}(S_j)| \ge 2l-1.$$
Summing over all $T_i$ gives
$$\sum_{j=1}^{l}|\delta_{G'}(S_j)| \ge (2l-1)t.$$
However, we also know that 
$$\sum_{j=1}^{l}|\delta_{G'}(S_j)| \le \left(2-\frac{3}{4}\eps\right)tl.$$
Hence
$$(2l-1)t \le \left(2-\frac{3}{4}\eps\right)tl \quad \Rightarrow \quad l \le \frac{4}{3\eps}.$$
Thus $\omega(G_{\mathcal{C}}) \le \frac{4}{3\eps}$, which implies $\chi(G_{\mathcal{C}}) \le 7 \cdot \frac{16}{9\eps^2} \le 13\eps^{-2}$.

Every set in $\mathcal{C}$ must be a fundamental cut of at least one of the trees $T_1, \ldots, T_t$.
So we can compute $\mathcal{C}$ by simply enumerating all these fundamental cuts, and from that construct the cross graph $G_\mathcal{C}$.
 As noted in \cite{Davies22}, the bound on the coloring number of $G_{\mathcal{C}}$ does yield an efficient construction of a coloring that matches this bound, which gives us the desired laminar families.
\end{proof}
This completes the proof of \Cref{lem:pritchard-inductive-step}, and hence \Cref{thm:weak-pritchard}.
\subsubsection{An Elementary Proof}
Here, we show another proof of \Cref{lem:union-of-few-laminar-families} which does not make use of the polygon representation of near-minimum cuts. 

\begin{proof}[Proof of \Cref{lem:union-of-few-laminar-families}]
Let $G_{\mathcal{C}}$ denote the graph where the vertices are the elements of $\mathcal{C}$ and two vertices are adjacent if and only if the sets they represent cross. We show that the maximum degree of $G_{\mathcal{C}}$ is at most $22\eps^{-2}-1$ (which implies its chromatic number is at most $22\eps^{-2}$).

Let $c_1 = 2-\eps$ and $c_2 = 2-\frac{3}{4}\eps$, so $\lambda(G') \ge c_1 t$ and for all $S \in C$, $|\delta_{G'}(S)| < c_2t$. Let $T_1,T_2,\dots,T_{t}$ be edge-disjoint spanning trees of $G'$. For each tree $T_i$, let $\mathcal{O}_i$ denote the set of all cuts $S \in \mathcal{C}$ such that $|\delta_{T_i}(S)| = 1$. Note that $\mathcal{O}_i$ is a laminar family, since the fundamental cuts of $T_i$ do not cross.

Fix a cut $S \in \mathcal{C}$ and let $N(S)$ denote the set of cuts $S' \in \mathcal{C}$ such that $S$ and $S'$ cross. Our goal is to show that $|N(S)| \le 22\eps^{-2}-1$. Consider the bipartite graph $H$ where the left side consists of the cuts in $N(S)$, the right side consists of the trees $T_1,T_2,\dots,T_t$, and there is an edge between a cut $S'$ and $T_i$ if and only if $S' \in \mathcal{O}_i$. We will show the following two claims:
\begin{enumerate}
\item Every cut $S'$ on the left side is connected to at least $\frac{3}{4}\eps t$ trees on the right side.

\item Every tree $T_i$ on the right side is connected to at most $16\eps^{-1}$ cuts $S'$ on the left side.
\end{enumerate}
If these two statements are true, then the number of edges of $H$ is bounded below by $\frac{3}{4}nt \cdot |N(S)|$ and bounded above by $16\eps^{-1}t$, so $|N(S)| \le \frac{64}{3}\eps^{-2} \le 22\eps^{-2}-1$, as claimed.
\paragraph{Proof of 1.} A tree $T_i$ contributes at least $2$ edges to $\delta_{G'}(S')$ if $S' \not\in \mathcal{O}_i$ and $1$ edge to $\delta_{G'}(S')$ otherwise. Since $|\delta_{G'}(S')| \le 2t-\frac{3}{4}\eps t$, there are at least $\frac{3}{4}\eps t$ indices $i \in [t]$ such that $S' \in \mathcal{O}_i$, i.e. $S'$ is connected to at least $\frac{3}{4}\eps t$ trees on the right side.
\paragraph{Proof of 2.} The statement is equivalent to the inequality $|N(S) \cap \mathcal{O}_i| \le O(\eps^{-1})$. Let $x$ be the maximum number of pairwise disjoint sets in $N(S)$ and $y$ be the length of the longest chain in $N(S)$, i.e. the largest integer $y$ such that there exists $S_1,S_2,\dots,S_y \in N(S)$ with $S_1 \subsetneq S_2 \subsetneq \dots \subsetneq S_y$. Since $\mathcal{O}_i$ is a laminar family, we have $|N(S) \cap \mathcal{O}_i| \le xy$. Hence, it is sufficient to show that $xy \le 16\eps^{-1}$.

Firstly, we show that $x \le 2$. Let $S_1,S_2,\dots,S_x$ be disjoint sets in $N(S)$. Let $e(X,Y)$ denote the number of edges between vertex sets $X$ and $Y$. Note that 
$$2e(S_i \cap S, S_i \setminus S) = |\delta_{G'}(S_i \cap S)|+|\delta_{G'}(S_i \setminus S)|-|\delta_{G'}(S_i)| > (2c_1-c_2)t.$$
Thus, $e(S_i \cap S,S_i \setminus S) > (c_1-c_2/2)t = (1-\frac{5}{8}\eps)t$. Since $S_i$ are pairwise disjoint, we have
$$\sum_{i=1}^{x}e(S_i \cap S,S_i \setminus S) \le \delta_{G'}(S) \Rightarrow x\left(1-\frac{5}{8}\eps\right)t < \left(2-\frac{3}{4}\eps\right)t \Rightarrow x<3.$$

\begin{figure}[t]
\centering

\begin{subfigure}[t]{0.31\textwidth}
\centering
\resizebox{\linewidth}{!}{
\begin{tikzpicture}[
    every node/.style={font=\small},
    lab/.style={fill=white,inner sep=1pt}
]

\draw[very thick] (0,0) ellipse (3.2 and 1.15);
\node[lab] at (-2.75,-0.68) {$S$};

\draw[thick,dashed,blue]
    (0.55,0.20) ellipse (0.78 and 1.30);
\draw[thick,dashed,red]
    (0.55,0.20) ellipse (1.28 and 1.60);
\draw[thick,dashed,green!60!black]
    (0.55,0.20) ellipse (1.78 and 1.92);

\node[lab,text=blue] at (1.30,1.17) {$S_1$};
\node[lab,text=red] at (1.76,1.51) {$S_2$};
\node[lab,text=green!60!black] at (2.20,1.84) {$S_3$};

\end{tikzpicture}
}
\caption{A nested chain crossing $S$.}
\label{fig:chain}
\end{subfigure}
\hfill
%
\begin{subfigure}[t]{0.31\textwidth}
\centering
\resizebox{\linewidth}{!}{
\begin{tikzpicture}[
    every node/.style={font=\small},
    lab/.style={fill=white,inner sep=1.2pt}
]

\fill[orange!14,even odd rule]
    (-2.95,-2.05) rectangle (3.35,2.22)
    (0.55,0.20) ellipse (1.78 and 1.92);

\fill[green!12,even odd rule]
    (0.55,0.20) ellipse (1.78 and 1.92)
    (0.55,0.20) ellipse (1.28 and 1.60);

\fill[red!12,even odd rule]
    (0.55,0.20) ellipse (1.28 and 1.60)
    (0.55,0.20) ellipse (0.78 and 1.30);

\fill[blue!12]
    (0.55,0.20) ellipse (0.78 and 1.30);

\draw[very thick] (0,0) ellipse (2.75 and 1.02);
\node[lab] at (-2.35,-0.60) {$S$};

\draw[thick,dashed,blue]
    (0.55,0.20) ellipse (0.78 and 1.30);
\draw[thick,dashed,red]
    (0.55,0.20) ellipse (1.28 and 1.60);
\draw[thick,dashed,green!60!black]
    (0.55,0.20) ellipse (1.78 and 1.92);

\node[lab,text=blue] at (0.55,0.18) {$L_0$};
\node[lab,text=red] at (0.55,1.62) {$L_1$};
\node[lab,text=green!60!black] at (0.55,1.96) {$L_2$};
\node[lab,text=orange!80!black] at (-2.45,0.882) {$L_3$};

\end{tikzpicture}
}
\caption{The corresponding layers.}
\label{fig:layers}
\end{subfigure}
\hfill
%
\begin{subfigure}[t]{0.31\textwidth}
\centering
\resizebox{\linewidth}{!}{
\begin{tikzpicture}[
    every node/.style={font=\small},
    common/.style={thick,dashed,purple!70!black},
    inner/.style={thick,dashed,blue},
    outer/.style={thick,dashed,red},
    lab/.style={fill=white,inner sep=1.2pt}
]

\fill[gray!5] (0,0) ellipse (3.6 and 1.5);
\draw[very thick] (0,0) ellipse (3.6 and 1.5);
\node[lab] at (-3.05,-0.70) {$S$};

\coordinate (A) at (0.25,1.02);
\coordinate (B) at (0.25,-1.02);

\fill[red!16]
    (A)
    .. controls (2.20,0.82) and (2.20,-0.82) ..
    (B)
    .. controls (0.62,-0.58) and (0.62,0.58) ..
    cycle;

\draw[common]
    (A)
    .. controls (0.05,2.05) and (-1.55,2.25) ..
    (-1.70,0)
    .. controls (-1.55,-2.25) and (0.05,-2.05) ..
    (B);

\draw[inner]
    (A)
    .. controls (0.62,0.58) and (0.62,-0.58) ..
    (B);

\draw[outer]
    (A)
    .. controls (2.20,0.82) and (2.20,-0.82) ..
    (B);

\node[lab,text=blue] at (0.53,0.58) {$S_i$};
\node[lab,text=red] at (2.03,0.83) {$S_{i+1}$};
\node[text=red!80!black] at (1.40,0.00) {$L_i$};

\end{tikzpicture}
}
\caption{A pure layer $L_i=S_{i+1}\setminus S_i\subseteq S$.}
\label{fig:pure-layer}
\end{subfigure}

\caption{
A chain $S_1\subsetneq S_2\subsetneq S_3$ of sets crossing $S$
and its associated layers. A layer $L_i=S_{i+1}\setminus S_i$
is \emph{pure} when it is contained entirely in $S$ or entirely
in $V\setminus S$.
}
\label{fig:chain-and-layers}
\end{figure}
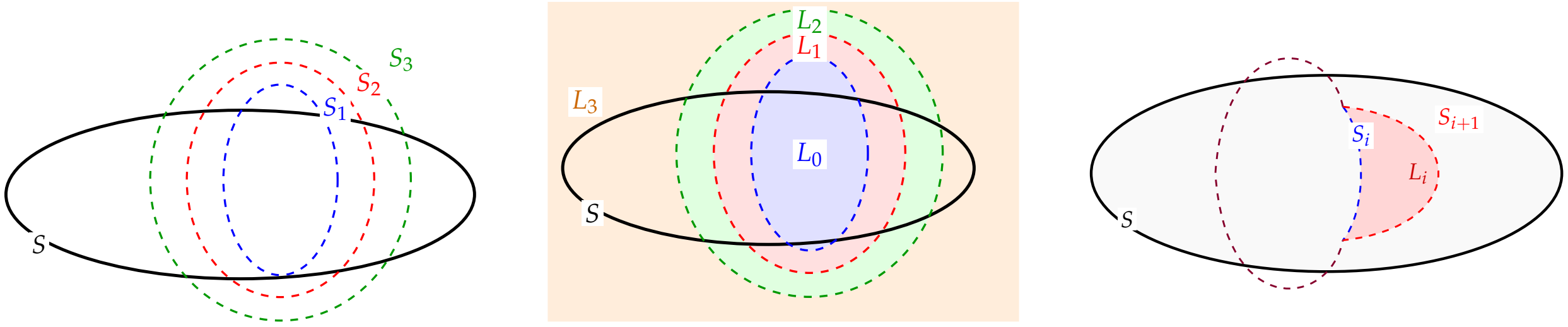
Next, we show that $y \le 8\eps^{-1}$. Suppose $S_1 \subsetneq S_2 \subsetneq \dots S_y$ is a chain in $\mathcal{N}(S)$. Partition $V$ into $y+1$ nonempty layers $L_0,L_1,L_2,\dots,L_y$ as follows:
$$L_0 := S_1,\qquad L_j := S_{j+1}\setminus S_j \quad (1\le j\le y-1),\qquad L_y := V\setminus S_y.$$

Call a layer \emph{pure} if it lies entirely on one side of $S$. Note that $L_0$ and $L_y$ are not pure since $S_1$ and $S_y$ cross $S$. Let $p$ be the number of pure layers. Thus, $p \le y-1$. \Cref{fig:chain-and-layers} shows how these sets and layers appear.

We will compute an upper bound and lower bound for $\sum_{i=1}^{y}|\delta_{G'}(S_i)|$. Since $S_1,S_2,\dots,S_y \in \mathcal{C}$, we have 
\begin{equation}\label{ineq:ub-sum-of-cuts}
\sum_{i=1}^{y}|\delta_{G'}(S_i)| < \left(2-\frac{3}{4}\eps\right)yt.
\end{equation}
On the other hand, let $Z$ be the number of edges between distinct layers. Note that
$$\sum_{i=1}^{y}|\delta_{G'}(S_i)| = Z + \sum_{i=1}^{y-1}e(S_i,V \setminus S_{i+1}).$$
Indeed, for every edge connecting layers $L_u$ and $L_v$ with $u<v$, both sides count it $v-u$ times: once for each of $|\delta_{G'}(S_i)|$ for $i \in \{u+1,u+2,\dots,v\}$ on the left hand side, once in $Z$, and once for each of $e(S_i,V \setminus S_{i+1})$ for $i \in \{u+1,u+2,\dots,v-1\}$. Now, we lower bound $Z$ and $\sum_{i=1}^{y-1}e(S_i,V \setminus S_{i+1})$.

Splitting every layer by $S$ gives $2(y+1)-p$ nonempty parts. Each tree $T_i$ has $2y+1-p$ edges across these parts. Each such edge is either an inter-layer edge or in $\delta_{G'}(S)$. Hence,
$$Z + |\delta_{G'}(S)| \ge (2y+1-p)t \Rightarrow Z > (2y+1-p-c_2)t.$$

Next, we claim that each pure layer $L_i$ contributes at least $(c_1-c_2/2)t$ edges to $e(S_i,V \setminus S_{i+1})$. If $L_i \subseteq S$, then $A = S_i \setminus S$ and $B = (V \setminus S_{i+1}) \setminus S$ are two nonempty sets partitioning $V \setminus S$. Hence,
$$2e(A,B)=|\delta_{G'}(A)|+|\delta_{G'}(B)|-|\delta_{G'}(V \setminus S)|>(2c_1-c_2)t \Rightarrow e(A,B) > (c_1-c_2/2)t.$$
Thus, $e(S_i,V \setminus S_{i+1}) \ge e(A,B) > (c_1-c_2/2)t$. Similarly, if $L_i \subset V \setminus S$, then we can use $A = S_j \cap S$ and $B = (V \setminus S_{j+1}) \cap S$ instead. Hence, 
$$\sum_{i=1}^{y-1}e(S_i,V \setminus S_{i+1}) \ge (c_1-c_2/2)pt.$$
Thus,
\begin{align*}
\sum_{i=1}^{y}|\delta_{G'}(S_i)| &= Z + \sum_{i=1}^{y-1}e(S_i,V \setminus S_{i+1})
\\&> (2y+1-p-c_2)t+(c_1-c_2/2)pt
\\&> \left[y\left(2-\frac{5}{8}\eps\right)-1\right]t.
\end{align*}
Hence by \eqref{ineq:ub-sum-of-cuts} we have
\[ \left[y\left(2-\frac{5}{8}\eps\right)-1\right] < \left(2-\frac{3}{4}\eps\right)y \Rightarrow y \le 8\eps^{-1}. \qedhere
\]
\end{proof}

As mentioned, we conjecture (see \cref{conj:coloring-conjecture}) that the connectivity requirement is unnecessary to get the union of $f(\epsilon)$ laminar families. In this regime, the polygon representation does not apply. 
The more elementary approach above may be useful, but there are examples where the cross graph does not have bounded degree; the chromatic number would therefore need to be bounded directly.

\section{Some Remarks on the Splitting Hypothesis}

Recall that the splitting hypothesis is that every $k$-edge-connected graph can be split into two graphs that are $\frac{k}{2}-O(1)$-edge-connected, or equivalently that $f(k,k) \le 2k+O(1)$. First, we show that our techniques imply a weak version of this conjecture. 
The proof of the following is almost identical to the proof of \Cref{thm:weak-pritchard} from \Cref{lem:pritchard-inductive-step}, except that the final step of the induction ends with the union of many spanning trees.
\begin{theorem}
For every $\eps > 0$, there exists some $\delta>0$ such that for all positive integers $k$, every $k$-edge-connected graph $G$ can be split into a $\lfloor(1-\eps)k\rfloor$-edge-connected and a $\lfloor \delta k\rfloor$-edge-connected spanning subgraph, i.e.
$$f(\lfloor (1-\eps)k \rfloor ,\lfloor \delta k \rfloor) \le k.$$
\end{theorem}
\begin{proof}
We may assume that $k$ is even, and $\epsilon \leq 1/2$. 
Let $\eta_i = \frac{1}{4}\left(\frac{3}{4}\right)^i$ for all $i \ge 0$. Choose $s$ such that $\eps/4 \le \eta_s \le \eps/2$. Define

$$ \delta:=\frac{\eps}{176 \cdot 44^{10\eta_s^{-2}}}, \qquad r_i = \lfloor \delta k \rfloor \cdot \prod_{j=i}^{s-1}44^{\lfloor 4\eta_j^{-2}\rfloor}\quad \text{for all }i \geq 0, \qquad C:=r_0.$$
Note that
$$88C \le 88\delta k \cdot \prod_{j=0}^{s-1}44^{\lfloor 4\eta_j^{-2}\rfloor} \le 88\delta k \cdot 44^{10\eta_s^{-2}} = \frac{\eps}{2}\cdot k.$$
This in particular implies $88C \leq k/4$, allowing us to apply \Cref{lem:pritchard-3-4} and \Cref{lem:pritchard-inductive-step}. 
First, apply \Cref{lem:pritchard-3-4} to get a $(1/4,C,C)$-subgraph $H_0$ of $G$. 
Given a $(\eta_i, r_i, C)$-subgraph $H_i$, \Cref{lem:pritchard-inductive-step} immediately provides us with an $(\eta_{i+1}, r_{i+1}, C)$-subgraph $H_{i+1}$.
Applying this repeatedly starting from $H_0$, we obtain an $(\eta_s, r_s, C)$-subgraph $H_s$. 

The subgraph $H_s$ satisfies
$$\lambda(G-H_s) \ge (1-\eta_s)k-88C \ge (1-\eps/2)k-\eps k/2 \ge (1-\eps)k$$
and contains $r_s = \lfloor \delta k \rfloor$ edge-disjoint spanning trees, so $\lambda(H_s) \ge \lfloor\delta k\rfloor$ as desired.
\end{proof}

Finally, we note that OpenAI's recent manuscript on the strong thin tree conjecture~\cite{OpenAIStrongThinTree} implies that $f(k,k) \le 3k + o(k)$. In particular, the constants in Proposition 6.1 and 6.2 in their paper can be easily modified to obtain the following more general version of their Proposition 6.2:
\begin{lemma}
For every fixed $p\in(0,1)$, there exists a $k$ such that every
$k$-edge-connected graph $G$ contains a spanning
subgraph $H$ such that $H$ contains $\bigl(\frac{p}{2}-o(1)\bigr)k$ edge-disjoint spanning trees and
$$\lambda(G-H) \ge (1-p-o(1))k.$$
\end{lemma}
Taking $p=2/3$ shows that $f(k,k) \le 3k+o(k)$. It is still open whether the techniques in~\cite{OpenAIStrongThinTree} can be used to prove the splitting hypothesis. However, notice this lemma is asymptotically tight as stated: for example, a cycle with $k/2$ copies of each edge cannot be more than $(1-p)k$-edge-connected after removing $pk/2$ spanning trees. 

\section*{AI Usage Statement}

The main results of this paper were obtained through collaborative interactions with OpenAI's Astra 6 model, and build on prior work of the authors. Astra 6 and Anthropic's Claude Opus 5.5 model were also used to provide comments on the draft manuscript and generate the figure. The exposition is solely by the authors. 

\printbibliography
\end{document}